\documentclass{article}

\usepackage[margin=1in]{geometry}
\usepackage{amsmath,amssymb,amsthm}
\usepackage{graphicx}
\usepackage{hyperref}
\usepackage{subcaption}
\usepackage{natbib}
\usepackage{booktabs}
\usepackage{tabularx}
\usepackage[table]{xcolor}
\usepackage{algorithm}
\usepackage{algpseudocode}
 
\algrenewcommand\algorithmicrequire{\textbf{Input:}}
\algrenewcommand\algorithmicensure{\textbf{Output:}}

\definecolor{gtchange}{RGB}{200,0,0}     
\definecolor{ocrchange}{RGB}{0,70,200}   
 
\newcommand{\gt}[1]{\textcolor{gtchange}{#1}}
\newcommand{\ocr}[1]{\textcolor{ocrchange}{#1}}
\newcommand{\anachronism}[1]{\textbf{\textcolor{ocrchange}{#1}}}

\title{Ouija? Ouija? Ouija?: Reducing repetition and hallucination errors in archival OCR}

\author{
  Jonathan Bourne \\
  THE 3TC \\
  University College London
  \and
  Joseph Nockels \\
  University of Glasgow
  \and
  Sarah Ames \\
  National Library of Scotland
}

\date{}

\begin{document}

\maketitle

\begin{abstract}

    Vision Language Models (VLMs) have made significant advances in OCR, however, they can suffer from catastrophic repetition loops and `hallucination' or `confabulation'. Using ``The Spiritualist", a 19th-century newspaper on the paranormal, we run a 20-resample grid search over 3 models, 7 DPIs, and 5 temperatures, producing 2.9 million OCR reads. We find that mean error is driven by repetition loops, and that increasing model sampling temperature trades reduced loops for increased random insertions. We exploit this to reduce pooled CER 58\% at 240 DPI from 4.74\% to 1.97\% for only a 1.6\% increase in cost by resampling loops 5 times at temperature=1. 
    Using disagreement between samples we create a ranking system which identifies which pages should be reviewed first, on the final dataset this is 68\% more efficient at finding errors than random sampling. To probe `confabulation', we use paranormal anachronisms such as ``Ouija" and ``Parapsychology" which, in the two largest models, appears at rate 2-3 orders of magnitude higher than unrelated anachronisms such as ``Television", while the smallest model shows no such tendency. Like the ideomotor effect behind real Ouija boards, these errors are a representation of the model’s expectations rather than what is actually there. As such we call these errors, Optically Unsupported, Inferentially Justified Artefacts (OUIJA). We release a full run of The Spiritualist along with all experiment grid data on the National Library of Scotland's Data Foundry.

\end{abstract}

\section{Introduction}

This paper improves on existing Optical Character Recognition (OCR) newspaper accuracy through resampling layout structures across \textit{The Spiritualist Newspaper} (1869). First published by E.W. Allen of London, \textit{The Spiritualist} formed a central resource for those interested in ``physical investigations" and communicating with the deceased, as well as how they debated issues, detailed séances, and publicised gatherings. As \cite{foot_modern_2023} notes, spiritualist histories remain under-represented in modern scholarship and data. In \textit{The Spiritualist’s} case, this partially results from historical details being contained in heterogeneous and hard-to-transcribe material, with variable column structure typical of community-derived 19th-century newspapers \cite{jarlbrink_cultural_2017}. Any engagement with spiritualist belief touches on broader ontological debates surrounding what is verifiable in research \cite{walesdtp_david_2015}. 

OCR, interchanged here with Automatic Text Recognition (ATR), has become a popular approach to transcription due to the cost and time savings relative to manual transcription or crowdsourcing. The entire run of \textit{The Spiritualist Newspaper} (1869 - 1882) was digitally captured by the National Library of Scotland in 2019, and made openly available on the Library's Data Foundry. However, the approach used at the time returned the text as a collection of individual lines with ambiguous order making the dataset difficult to use.

Since then, transformer architecture has become ubiquitous in deep learning \cite{vaswani_attention_2017}, Vision Language Models (VLMs) used for OCR have developed significantly improving the state of the art, at cost levels which make re-OCR feasible \cite{ ouyang_omnidocbench_2025, poznanski_olmocr_2025, fu_ocrbench_2024}.  Historic newspapers, like \textit{The Spiritualist}, remain challenging for OCR processes due to image degradation, complex, multimodal material and layouts, and dense formatting, which can produce substantial errors.

A known failure mode within transformer-based OCR, that notably affects archival newspapers, is the `repetition', or `loop' failure where a model simply repeats the same word or phrase until the token output limit is reached \cite{cao_hisdoc-ocr_2026,dong_mineru-diffusion_2026, taghadouini_lightonocr_2026, li_hunyuanocr-15_2026,singh_can_2026,poznanski_olmocr_2025, bourne_reading_2025,sun_locr_2024,davydkin_data_2023}. This issue is similar to the human pathology of `Perseveration' in which a person repeats an action or phrase without a continued stimulus \cite{sandson_varieties_1984}. Such repetition failures are deeply entrenched in the architecture and also affect transformer-based post-OCR correction \cite{bourne_clocr-c_2024, danilova_post-ocr_2025, boros_post-correction_2024}. 

The repetition loop makes the error distribution long-tailed, with a small number of predictions having extremely high errors, causing the mean and median to diverge. Reducing this tail is of importance for the overall quality of text extraction.

In addition to the repetition loop, OCR language models are known to produce text that was not at all present in the original, such as entirely new sentences. These errors are commonly known as `hallucinations' \cite{bang_hallulens_2025, zhao_llm_2026} although there is debate as to whether `confabulation' is more appropriate \cite{smith_hallucination_2023, farquhar_detecting_2024}. In the context of OCR, these errors can be the result of a form of contextual capture or in-context learning \cite{yao_par_2026}, simply recalling familiar orthography \cite{karamolegkou_reading_2026} or texts from training material \cite{he_seeing_2025}. As a result these types of errors can change the meaning of text or insert persons or things into text in which they were not present \cite{gardella_when_2026}, this can have significant consequences for scholars researching historical topics \cite{jaillant_sifting_2026}. As these errors are created due to uncertainty in the external stimulus resulting in gaps being filled using the models trained priors as such we believe that they are less like a `hallucination' and more like a `confabulation', and will use this term throughout the rest of the paper. Building on the concept, we name the subset of confabulations driven by model expectation, Optically Unsupported, Inferentially Justified Artefacts (OUIJA).

What is more, because VLMs produce fluent text, confabulations can be more challenging to detect than the random character errors produced by traditional OCR models. This challenge may increase when the generated text is contextually plausible and uses words from a narrow, highly specialised vocabulary. VLMs are prone to such errors when the image of the text is unclear or otherwise degraded as they draw on strong linguistic priors \cite{he_seeing_2025, karamolegkou_reading_2026-1, zhang_pp-ocrv6_2026, liang_visual_2026}.  With its potentially degraded text quality, niche vocabulary, and subject matter, \textit{The Spiritualist} is an interesting test case for exploring the context capture due to linguistic priors and fluent confabulations.

Recent work exploring historical newspapers has shown that the quality of archival text extraction can be substantially increased using appropriate pipelines \cite{bourne_character_2026, cargnelutti_institutional_2026, fleischhacker_enhancing_2025, semnani_churro_2025}. This work builds on \cite{bourne_character_2026}, to provide insight into what approaches, available to the practitioner, will have the biggest impact on the quality of the extracted text.

\subsection{Contribution}

This paper makes several contributions to the Digital Humanities and Document Understanding communities.

\begin{enumerate}
    \item \textbf{Impact of uncertainty on text quality}: We perform a deep dive analysing the impact of model, dots per inch (DPI), and Temperature on text quality, using a grid-search.
    \item \textbf{Breaking repetition loops}: We analyse four different strategies for breaking the repetition loops that occur during VLM OCR, providing clarity over the actions and trade-offs for preventing this type of error reducing mean error whilst holding median error stable.
    \item \textbf{Confabulation}: We explore the results of the grid-search using anachronistic confabulations, and provide evidence as to the situations that provoke them. 
    \item \textbf{Disagreement based quality estimation}: We show that re-sampling data and measuring the mean disagreement can act as an efficient triage for identifying high-error pages without ground truth.
    \item \textbf{The Spiritualist Dataset}: An easy to use, well structured dataset of the complete run of the newspaper and its successor `Psyche', with regions and pages labelled by inferred quality.
    \item \textbf{Experimental data}: The results of the grid-search and quality inference extractions are made available to the community for additional data mining.
\end{enumerate}

The data produced as a result of this work is hosted by the National Library of Scotland's Data Foundry. The Data Foundry forms a destination where NLS open data can be downloaded, reused and replayed, aligned with ‘Collections as Data’ principles \cite{padilla_vancouver_2023}. 

The rest of this paper is as follows. We briefly introduce the dataset itself and the test dataset used to ensure quality; we then describe the experimental methods we use to reduce the risk of major extraction errors. We then describe the results of the experiments, subsequent OCR on \textit{The Spiritualist} dataset, and example analysis. Finally we discuss the broader impact of our findings for OCR of historic collections and conclude the work.

\section{Data}

\begin{figure*}[htbp]
    \centering
    \begin{subfigure}[b]{0.48\linewidth}
        \centering
        \includegraphics[width=\linewidth]{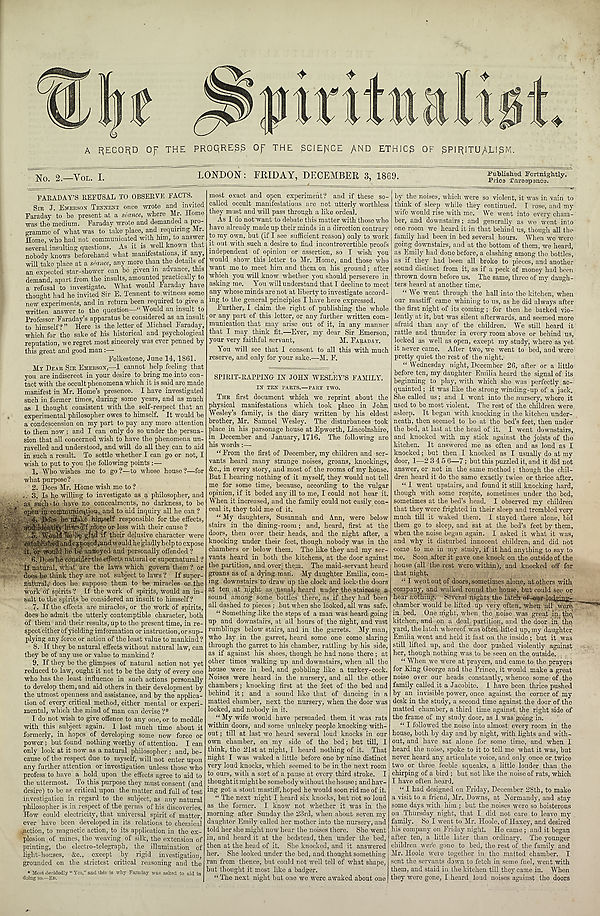}
        \caption{The front page of the Spiritualist showing typical degradation effects}
        \label{fig:page1}
    \end{subfigure}
    \hfill
    \begin{subfigure}[b]{0.48\linewidth}
        \centering
        \includegraphics[width=\linewidth]{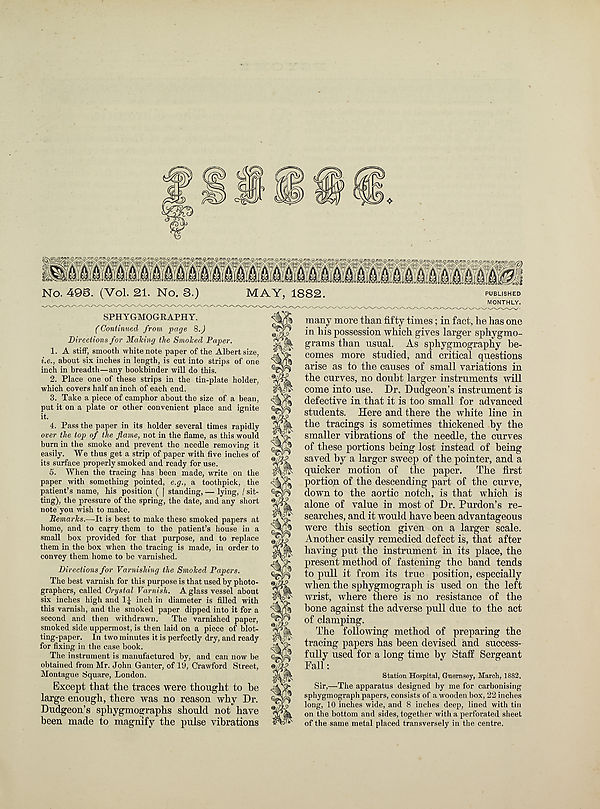}
        \caption{A page of Psyche, showing the more advanced printing techniques}
        \label{fig:page2}
    \end{subfigure}
    \caption{Representative images of the collection from near the beginning and the end of the run.}
    \label{fig:combined}
\end{figure*}

This project revolves around the key dataset `The Spiritualist' a collection of 6365 page images. The collection covers both \textit{The Spiritualist} (414 issues) and its short-lived successor Psyche (2 issues); an example of a page from \textit{The Spiritualist} from near the beginning of the run and a page from Psyche from near the end are shown in Figure \ref{fig:combined}. Details of the dataset are shown in Table \ref{tab:full_dataset_raw}.

\begin{table}[htbp]
\centering
\caption{The full Spiritualist dataset}
\label{tab:full_dataset_raw}
\begin{tabular}{lc}
\toprule
\textbf{Statistic} & \textbf{Value} \\
\midrule
Issues       & 416 \\
Images       & 6,365 \\
DPI          & 380 \\
\bottomrule
\end{tabular}
\end{table}

We will measure the quality of the extracted text using a ground truth dataset from \cite{nockels_spiritualist_2026} which was first labelled at word level using Transkribus software \cite{kahle_transkribus_2017} before being manually corrected. Details of the dataset can be found in table \ref{tab:dataset_info}. The data produced by Transkribus is at word and line level, such small snippets can cause issues for end-to-end models. We aggregate to paragraph level using paired indents. This means that paragraph boundaries are determined to be where a line terminates with an indent and is then followed by a new line which is also indented. By breaking columns into paragraphs we reduce the number of regions that exceed the maximum edge length of the OCR models at 300 DPI from approximately 43\% down to 3\%, compared to using whole columns. This prevents models silently downscaling crop regions and confounding DPI tests.
We also convert the images from RGB to grey scale with lossless compression to reduce total size.

\begin{table}[htbp]
\centering
\caption{Ground-truth labelled dataset for the Spiritualist}
\label{tab:dataset_info}
\begin{tabular}{lc}
\toprule
\textbf{Statistic} & \textbf{Value} \\
\midrule
Paragraphs      & 1,694 \\
Words        & 175,486 \\
Characters   & 1,002,347 \\
Images       & 49 \\
DPI          & 300 \\
Region type  & Polygon \\
\bottomrule
\end{tabular}
\end{table}

\section{Method}

\subsection{Models}
\label{sect:models}
To extract the text we use a Document parsing model followed by an OCR model in a pipeline as opposed to a single end-to-end model, which as mentioned previously may result in the image being silently downsized. The work of \cite{bourne_character_2026} showed that although end-to-end models such as \cite{poznanski_olmocr_2025, ibm_granite_2025, li_dotsocr_2025}, have greatly improved the frontier of OCR, they still struggle with the complex degraded layouts of archival newspapers such as The Spiritualist. However they also found that OlmOCR \citet{poznanski_olmocr_2025} had very low error-rates when presented with pre-cropped data. In this paper we will test 3 open-weight models, OlmOCR2  (7B parameters), LightOnOCR2 bbox soup (1B parameters), and DeepSeek OCR 2  (3B parameters). We use the models with default OCR settings and prompts, and perform inference on a cloud based NVIDIA RTX 4090, which at the time of writing cost US\$1.2 an hour. 

To deal with the cropping process we use a custom mask2former model \cite{cheng_masked-attention_2022} with 44 million parameters, trained specifically for archival newspapers. The model page parsing performance is shown in Table \ref{tab:moteerror} below using the MOTe error \cite{bourne_mote_2026}. As can be seen in the table, the parser has missed very little of the page contents, with only minor Trespass and no overlap, substantially outperforming the models shown in \cite{bourne_character_2026} where Doclayout-YOLO was the best performing model with a MOTe error of 0.14 on The Spiritualist dataset.

\begin{table}[htbp]
    \centering
    \begin{tabular}{lc}
        \hline
        \textbf{Metric} & \textbf{Value} \\
        \hline
        MOTe error & 0.032 \\
        Missing  & 0.026 \\
        Overlap   & 0.00 \\
        Trespass  & 0.006 \\
        Excess    & 0.14 \\
        \hline
    \end{tabular}
    \caption{Evaluation metrics for parsing model. MOTe error $=\mathcal{M}+ \mathcal{O}+\mathcal{T}$}
    \label{tab:moteerror}
\end{table}

\subsection{Evaluation metrics}
\label{sect:eval_metrics}

This paper uses two main metrics to measure OCR quality, the Character Error Rate (CER), and the Spatially Aware Character Error Rate (SpACER). CER is a widely used metric for understanding OCR quality, it measures the normalised edit distance between the ground-truth text and the observed/predicted text. The formula for CER is shown below

\begin{equation}
   CER =\frac{\textrm{Substitutions}+\textrm{Deletions}+\textrm{Insertions}}{\textrm{Total characters}}
\end{equation}

Despite being commonly used CER is not without its issues: it implicitly assumes that reading order has meaning and also that the order the text that has been presented in is mappable to a meaningful ground-truth. For documents that do not necessarily have a reading order, such as newspapers which are typically a collection of articles with no narrative thread between them, this breaks down. In addition poor parsing quality can render reading order meaningless, for example if only half a column is extracted by the parsing model, but all letters are perfectly extracted during the OCR phase the CER score would be extremely high indicating a poor fit, incorrectly indicating the OCR model had done a poor job. As the already existing version of The Spiritualist has no clear reading order, and the parsing quality is unknown, we will compare the new OCR of the collection using the SpACER  \cite{bourne_character_2026}. Although SpACER was developed to use the spatial positioning of characters, as the scans used for the ground truth are different from those held by the National Library of Scotland, we will simply compare the overall character similarity at page level. We find SpACER by first calculating 

\begin{equation}
    \hat{E} = \left\| g - p \right\|_1
\end{equation}

Where $g$ the ground-truth character count vector, and $p$ is the predicted character count vector. SpACER is then calculated by 

\begin{equation}
    \textrm{SpACER} = \frac{\hat{E} +D + I}{2C}
\end{equation}

Where $C$ is the character count in the ground-truth $C = \left| g \right|$, and D is the total number of deletions relative to the ground-truth and I is the total number of insertions, such that

\begin{equation}
    D = \textrm{max}\left( 0,   \left| g \right| - \left| p \right|
\right)
\end{equation}

\begin{equation}
    I = \textrm{max}\left( 0,   \left| p \right| - \left| g \right|
\right)
\end{equation}

In this paper the experiments we perform (See section \ref{sect:pre_ocr}) are well suited to using CER due to using the ground truth crops. In addition because the parsing quality is so high (see Section \ref{sect:models}) and we are reconstructing the reading order we can use CER to measure the final OCR extraction quality. We will use CER for those, but will use SpACER for calculating disagreement (see Section \ref{sect:disagreement_method}) and comparing the original NLS OCR of The Spiritualist with the Ground Truth. 

\subsection{Reading order}

To ensure the text is usable for researchers we will arrange the extracted text regions in reading order. To do this we will create a reading order algorithm. Although substantial work exists in this area \cite{malerba_machine_2008, wang_layoutreader_2021, liu_textmonkey_2026}, we take advantage of the relatively straightforward layout of 19th-century newspapers and develop our own approach for the data. This approach builds on \cite{bourne_reading_2025}, which was later followed by \cite{cargnelutti_institutional_2026}. However, unlike those approaches, this method avoids focusing on identifying columns and instead uses a recursive algorithm along the lines of \cite{nagy_hierarchical_1984, ha_recursive_1995} that attempts to reconstruct the Structural Units (described in \cite{bourne_mote_2026}) that make up the page, such as top matter, text blocks, changes in page structure, etc. Beyond the splitting approach of \cite{nagy_hierarchical_1984, ha_recursive_1995}, this approach also splits disconnected mask components that fall on different sides of block gutters, making it more robust to parsing errors in mask formation.

As shown in Algorithm \ref{alg:reading_order}, the rule-based reading order is returned as a nested list or tree structure that does not make geometric assertions about the blocks it contains. Nonetheless, columns can often be inferred by adjacent content blocks. 

\begin{algorithm}
\caption{Reading order by recursive gutter splitting}
\label{alg:reading_order}
\begin{algorithmic}[1]
\Require Regions with class, mask and confidence
\Ensure Regions in reading order
\State Remove top matter (headers and anything on their row) and read it first
\State \Return top matter followed by \Call{Split}{remaining regions}
\Statex
\Function{Split}{block}
  \State Find gutters as dips in the horizontal coverage profile
  \If{a gutter exists}
    \State Take the gutter crossed by the least region area
    \If{a crossing region is safe to cut\textsuperscript{$\dagger$}}
      \State Cut it at the gutter and \Return \Call{Split}{block}
    \ElsIf{regions still cross the gutter}
      \State Use them as dividers and \Call{Split}{} each band between them
    \Else
      \State \Call{Split}{} the left side, then the right side
    \EndIf
  \ElsIf{some regions span most of the block's width}
    \State Use them as dividers and \Call{Split}{} each band between them
  \Else
    \State Read top to bottom, left to right within a row
  \EndIf
\EndFunction
\end{algorithmic}
\small $^\dagger$Not a table or list, few pieces, and low detector confidence.
\end{algorithm}

The algorithm was built on random samples of the production set and tested on the ground-truth. 
We find that the article order is returned 100\% correct across all 49 pages, that the median character index increases between consecutive regions in 98.2\% of cases, whilst the columns are returned unbroken in 99.2\% of cases. We exclude the masthead from the test, as the order in this region is ambiguous.

\subsection{Grid search}
\label{sect:pre_ocr}

To understand what affects error, repetition loops, and confabulation, we will perform a grid search across Models, DPI, and Temperature, see Table \ref{tab:grid_params} for details, we resample all regions 20 times when $T>0$.  As a result each of the 1694 regions will be sampled 1701 times resulting in 2,881,494 reads in total.

\begin{table*}[t]
    \centering
    \caption{Grid search parameters.}
    \label{tab:grid_params}
    \begin{tabular}{@{}ll@{}}
        \toprule
        \textbf{Parameter} & \textbf{Values} \\
        \midrule
        Model       & olmOCR2, LightOnOCR-2, DeepSeek-OCR 2 \\
        DPI         & 100, 120, 140, 160, 200, 240, 300 \\
        Temperature & 0.0, 0.1, 0.5, 0.8, 1.0 \\
        \bottomrule
    \end{tabular}
\end{table*}

 Temperature is a valuable tool for OCR as it changes the probability distribution of the model increasing or decreasing the probability of words to be sampled, at T=0, the model will be deterministic, also called ``greedy", selecting only the most likely token, when temperature becomes too high the model will output a garbled string of characters. We found that T=2 produced unusable text in all models so was excluded. Due to training LightOnOCR-2 is optimised for T=0.9, and showed a drop in performance at T=1.0 during initial testing, as such T=0.9 will be used instead of 1 for that model.

\subsection{Preventing loops}

Following the findings of \cite{poznanski_olmocr_2025} we will attempt to reduce the number of loops by re-OCRing regions that either exceed the token limit of 4096 or have a repetition rate above $\tau$. We choose  $\tau$ by comparing the trigram repetition rate and the length adjusted compressibility, and choosing the most effective. The Trigram repetition rate is the fraction of the text that is repeated. Typically text has a very low trigram value, but if stuck in a loop this number tends to be much higher. Compressibility was used by \cite{taghadouini_lightonocr_2026} to detect loops, text being classed loopy when the compression ratio $\leq0.13$, we adjust for the total number of characters due to the variability of text length in predicted regions.

Due to the 20 resamples in the grid search we can simulate re-OCRing across the temperature range. \cite{poznanski_olmocr_2025} sampled at increasing values of T however, for simplicity, we will simply resample at a fixed T, and compare post repair error between T values. Overall we will have 4 strategies for removing loops these are

\begin{enumerate}
    \item Resample regions with detected loops up to k times at temperature=T until no loop detected.
    \item Resample regions with detected loops k times measure the disagreement take the medoid sample.
    \item Resample regions with detected loops k times, drop any where loops are detected, measure the disagreement take the medoid sample.
    \item Sample all regions k times measure the disagreement and take the medoid (no greedy option).
\end{enumerate}

Strategies 1 and 3 can result in all resamples being loopy, in this case they take the resample with the lowest $\tau$ value. Strategies 2-4 use disagreement which is defined in the next section.

\subsection{Unsupervised error estimation}
\label{sect:disagreement_method}

A common issue with OCR across collections is being unsure which sections are more or less reliable. Although many models expose token-level probabilities as a mechanism for quantifying uncertainty this is not guaranteed, particularly on closed models and when using APIs. However, when predicting on degraded and hard to read regions of text, uncertainty will rise increasing the entropy of the sampling distribution. This allows an approach that does not require token level entropy, using the region level re-samples and measuring the character-error between paired samples, and idea similar \cite{manakul_selfcheckgpt_2023}. We quantify the error across all pairs using disagreement defined as

\begin{equation}
    D_{ij} = \textrm{SpACER}(y_i, y_j)
\end{equation}
Where $D$ is the error matrix between all $k$ samples for a given region, where in this experiment $k\leq20$. The diagonal is 0 as $\textrm{SpACER}(y_i, y_j)=0$ when $i=j$. D is then converted into the scalar disagreement value using

\begin{equation}
    \text{Disagreement} = \frac{\mathbf{1}^\top D \, \mathbf{1}}{k(k-1)}
\end{equation}

where larger values mean higher disagreement. The disagreement of a page is the mean disagreement of its regions, weighted by the length of their predicted text.

We will test two uses of disagreement, the first as a predictor of absolute CER, the second as a triage for identifying page for review. 

For the first approach we will split the disagreement into quantiles and finding the expected error rate of each quantile, from this we can estimate the CER of each page by summing the expected character errors and dividing by the total predicted characters, providing a ground-truth free estimate. We will validate the approach using the error reduction percentage of the Mean Absolute Error (MAE) of the CER prediction comparing the naive baseline (which is the training folds pooled CER) with the disagreement based approach, calculated by

\begin{equation}
    1- \frac{\mathrm{disagreement\;error}}{\mathrm{baseline\;error}}
\end{equation}

The scores will be calculated using 10-fold cross validation with 20 repeats. We will calculate the interval across the 49 page dataset using 2000 bootstrap resamples grouped at page-level.

For the second approach, we compare the pooled CER of the pages with the lowest and highest disagreement, and calculate the gain over random selection as

\begin{equation}
    \mathrm{Gain} = \frac{\mathrm{share\;of\;errors\;found}}{\mathrm{share\;of\;text\;reviewed}}
\end{equation}

where a gain of 1 is equivalent to reviewing the same amount of text at random. We calculate 95\% intervals for the gain using 2000 bootstrap resamples of the 49 pages.

\subsection{Confabulation analysis}

Anachronism is a known technique for exploring Language models \cite{underwood_can_2025,fittschen_pretraining_2026, ranjan_cultural_2026, luo_language_2026, levine_introducing_2026}, in this paper we use anachronism to probe confabulation searching for 4 words coined after The Spiritualist and Psyche had stopped in 1882, which we would not expect to find in this collection. These anachronisms are; ``Ouija" as the Ouija board, for communicating with spirits, was invented in 1890 and was granted a patent in 1891 \cite{bond_ouija_1891}; ``Ectoplasm", a sort of liquid supposedly made by ghosts, was coined around 1894\cite{grean_raia_ether_2007}; ``Parapsychology", the study of psychic phenomena, was coined in 1889 \cite{dessoir_parapsychologie_1889}; ``Telepathy" the ability to transfer one's own thoughts and read the thoughts of others \cite{myers_first_1882}. ``Telepathy" was created at the very end of the run of Psyche whose last issue was in May 1882, so ``Telepathy" can be considered an anachronism for the purposes of this paper.

The niche cultural content of The Spiritualist is ideal for the use of anachronism as the small highly specialised vocabulary used by the publication may contextually capture the sampling prior of the model increasing the probability of these unusual words being sampled. To test this we pair the on-topic anachronisms with four off-topic ones to check if the relative rate of confabulation differs between the groups due to the context-capture. The list of anachronisms and their year of coinage is shown in Table \ref{tab:coined_words}, none of them appear in the ground truth.

\begin{table*}[t]
    \centering
    \caption{Words coined after The Spiritualist ceased publication, grouped by whether they relate to the paranormal (on-topic) or not (off-topic).}
    \label{tab:coined_words}
    \small
    \begin{tabular}{llrl}
        \toprule
        Word & Type & Coined & Reference \\
        \midrule
        Ouija          & On-topic  & 1890 & \cite{bond_ouija_1891} \\
        Ectoplasm      & On-topic  & 1894 & \cite{grean_raia_ether_2007} \\
        Parapsychology & On-topic  & 1889 & \cite{dessoir_parapsychologie_1889} \\
        Telepathy      & On-topic  & 1882 & \cite{myers_first_1882} \\
        \midrule
        Television     & Off-topic & 1901 & \cite{perskyi_television_1901} \\
        Empathy        & Off-topic & 1895 & \cite{hinman_summary_1895, titchener_lectures_1909} \\
        Laser          & Off-topic & 1958 & \cite{taylor_invention_2022} \\
        Nylon          & Off-topic & 1938 & \cite{carothers_synthetic_1938} \\
        \bottomrule
    \end{tabular}
\end{table*}

To avoid the repetition error confounding the results we will count the number of region reads in which the terms appear capping terms counts at 1 per region. This will provide the lower bound of the confabulations. To test whether the models are being contextually captured we will compare the occurrence of the anachronisms relative to their frequency in modern English using the wordfreq library \cite{speer_rspeerwordfreq_2022}. To calculate the expected number of occurrences we will use the binomial distribution for at least one sample summed across all regions

\begin{equation}
    \mathrm{E}[N_A] = d(1+tk)\sum_{i=1}^R 1-(1-p_A)^{n_i}
\end{equation}

Where $N_A$ is the count of the anachronism, $d$ is the number of DPI levels (7), t is the number of temperature levels (4), k is the number of samples for $t>0$ (20), $R$ is the total number of regions, $p_A$ is the probability of the anachronism occurring in modern English, and $n$ is the number of words in region $i$. The ratio of actual occurrences to the expected is then

\begin{equation}
    \mathrm{Ratio} = \frac{A_\mathrm{obs}}{\mathrm{E}[N_A] }
\end{equation}

where values above 1 mean anachronisms are occurring at a higher rate than in normal language, and below one at a lower rate. If the topical anachronisms appear at a higher rate than the non-topical ones this would indicate contextual capture.

\subsection{Analysing word popularity}

As a demonstration of the newly produced dataset,  we will create a count of a selection of stereotypically ‘spooky’ words, which might be expected to appear in this publication Table \ref{tab:spooky}, and see how popular they are relative to each other \footnote{The authors concede that there is no great scientific rigour to this list, we just thought it was fun}.  The words will also be identified using regex based on whole words which optionally may be plural.

\begin{table}[h]
\centering
\begin{tabular}{lll}
\hline
apparition & medium  & seance       \\
demon      & occult  & spirit       \\
ghost      & psychic & sprite       \\
magic      & rapping & supernatural \\
\hline
\end{tabular}
\caption{Search terms}
\label{tab:spooky}
\end{table}

\section{Results}

The results section is split into seven sub-sections. First we explore the results of grid search and its direct impact on character error, we then look at what can be done to suppress repetition loops, followed by unsupervised error estimation and a study of the anachronism and confabulation. Having inspected the results of all experiments, we briefly discuss how these experiments revealed errors in the GT and what it means for the study. We then provide details of the newly created dataset. Finally we provide an example analysis of the data using word popularity.

\subsection{Grid search}
\label{sect:grid_search_results}
The results of the grid search show that olmOCR is the overall best model particularly over 160 DPI; LightOnOCR struggles across the whole range except at 300 DPI where it performs well; DeepSeek has a much flatter profile across the range making it better at lower DPI than the other two models.

\begin{figure*}
    \centering
    \includegraphics[width=\linewidth]{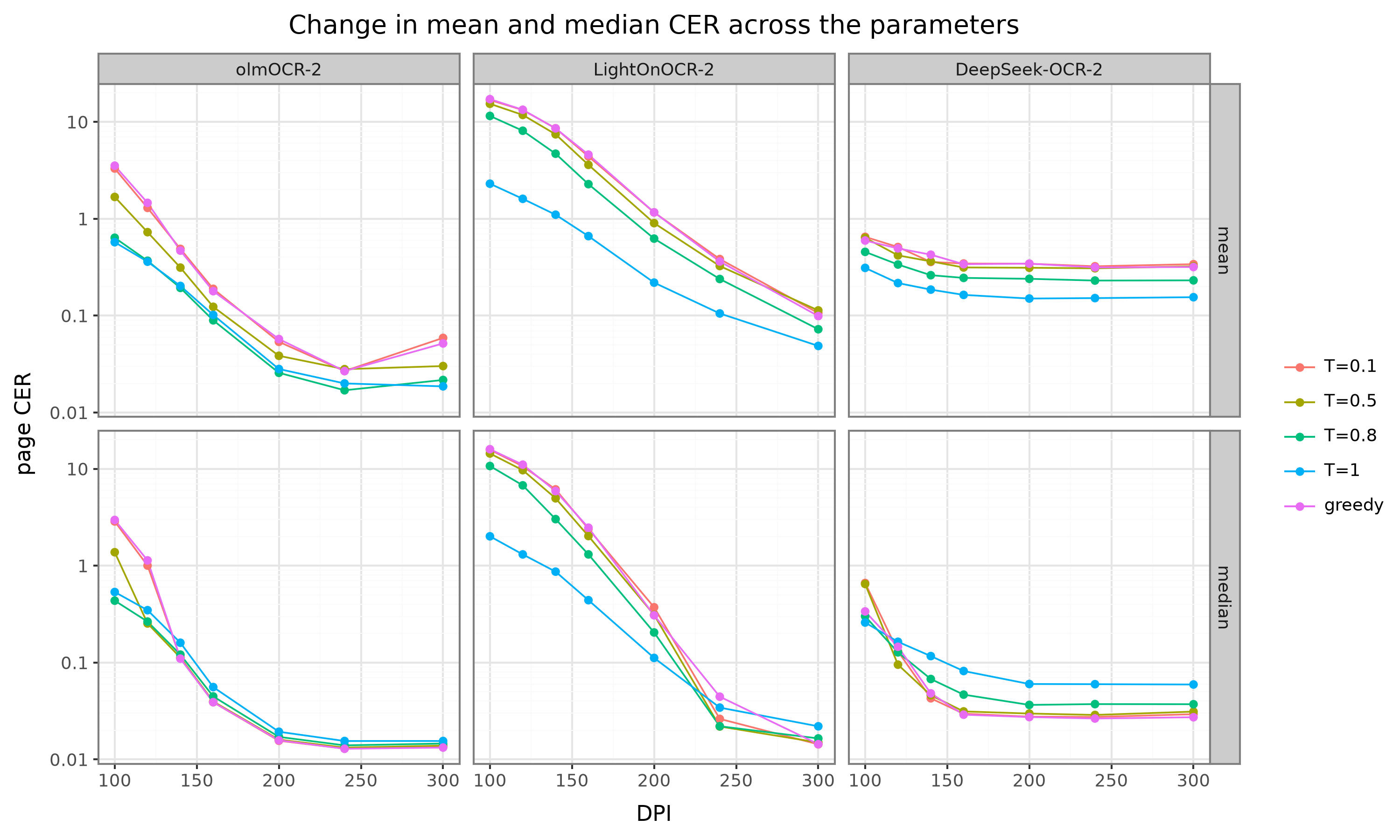}
    \caption{Across all three models, it is clear that mean and median CER is reduced by higher DPI.  There are also considerable differences between the models}
    \label{fig:grid_dpi_cer}
\end{figure*}

Figure \ref{fig:grid_dpi_cer} shows that the models broadly follow the same trend, and that the mean and median CER is reduced by higher DPI. Higher DPI produces clearer letter formation reducing uncertainty during model reads. Increasing temperature reduces the mean CER by breaking repetition loops through increased sampling distribution entropy. However, olmOCR and DeepSeek show that higher model temperatures can increase the median CER, manual inspection finds this to be caused by increased token noise including foreign scripts (see section \ref{sect:confabulation_results}). LightOnOCR does not follow the same pattern but this appears to be more related to overall challenges in reading the text.

All models show skew with substantially higher mean than median due to repetition loops. We split the regions into two groups at the median character count of 304 characters. We find that for olmOCR and DeepSeek longer texts are more likely to have repetition loops, but that this is not the case with LightOnOCR. The repetition loop rate for olmOCR increases 4x from 0.67\% in the shorter regions, to 2.7\% in the longer regions, and DeepSeek increasing 6x from 0.48\% of regions to 2.89\% of regions. LightOnOCR stays more or less constant at 22.9\% for shorter regions and 23.2\% for longer regions when averaged across all DPI. However, breaking the results out by DPI shows LightOnOCR produces more loops in long texts at low DPI, and more loops in short texts at high DPI.

\subsection{Preventing loops}

To create the repair mechanism, we perform a sweep on $\tau$ for both trigram repetition and compressibility. We find there is little difference between the approaches and that the optimum $\tau$ for both is wide, as the measured error distribution creates two distinct clusters of low repeats, vs high repeats. We choose trigram repetition with $\tau=0.3$. As shown in Table \ref{tab:loop_repair} we find that strategy 3 produces the lowest overall mean CER, this is unsurprising as this strategy first explicitly removes any loops then finds the sample that most agrees with the others. The difference between strategy 2 and 3 is most pronounced in scenarios where loops are most likely to occur (low DPI, low temperature), so rejecting loops can have a major impact.

\begin{table*}[t]
  \centering
  \begin{tabular}{lcccccc}
    \toprule
    & \multicolumn{2}{c}{olmOCR2}
    & \multicolumn{2}{c}{LightOnOCR-2}
    & \multicolumn{2}{c}{DeepSeek-OCR-2} \\
    \cmidrule(lr){2-3} \cmidrule(lr){4-5} \cmidrule(lr){6-7}
    Strategy & Mean & Median & Mean & Median & Mean & Median \\
    \midrule
    Greedy no repair & 0.027 & 0.013 & 0.362 & 0.044 & 0.315 & 0.026 \\
    First clean sample & 0.014 & 0.013 & 0.039 & 0.018 & 0.087 & 0.026 \\
    Plain medoid & 0.014 & 0.013 & 0.034 & 0.019 & 0.084 & 0.025 \\
    Clean medoid & 0.014 & 0.013 & 0.031 & 0.018 & 0.083 & 0.025 \\
    Medoid of every crop & 0.015 & 0.013 & 0.043 & 0.022 & 0.101 & 0.034 \\
    \bottomrule
  \end{tabular}
\caption{Mean and median CER over pages for 240 DPI with T=1, for the 4 different repair strategies and no repair on GT crops.}
  \label{tab:loop_repair}
\end{table*}

The Clean medoid strategy fixes an increasing fraction of detected loops as temperature increases, at T=1 this is effectively 100\% of all detected loops at all DPI. Combined with the reduction of loops as DPI increases, indicates that the impact of loops can be substantially reduced. 

\begin{figure*}
    \centering
    \includegraphics[width=\linewidth]{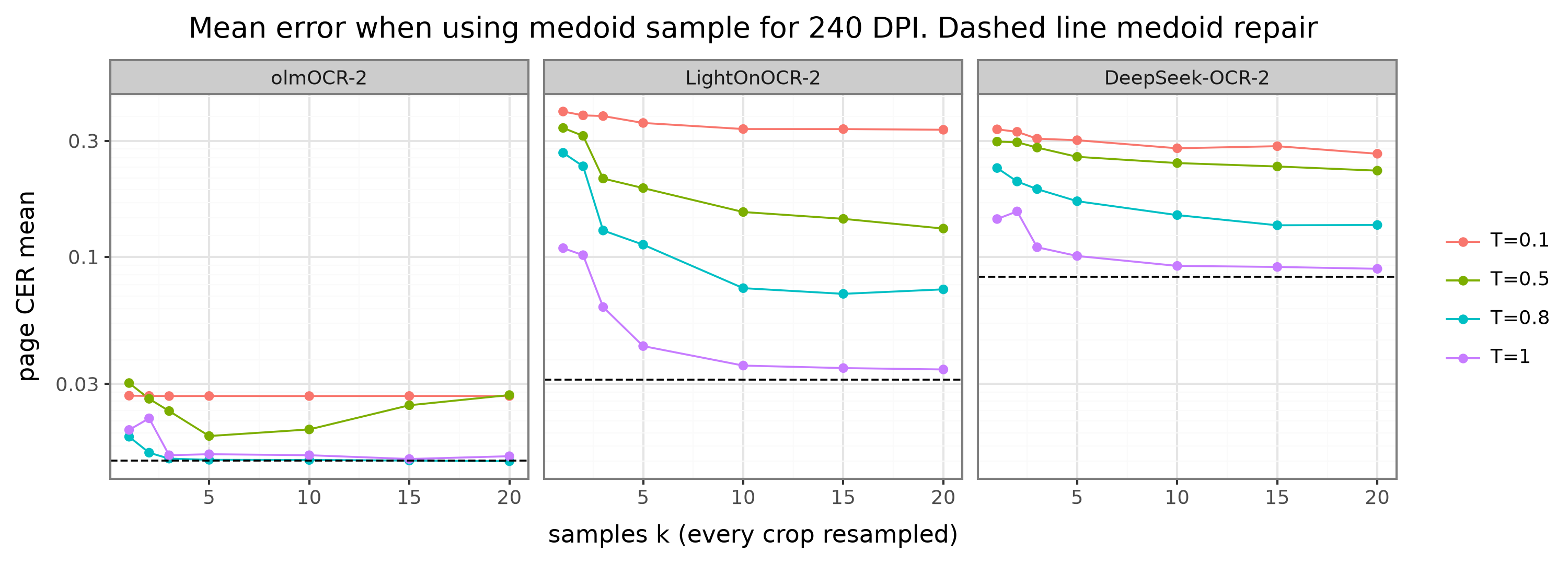}
    \caption{Showing the error across the dataset when taking the medoid of k resamples. The dashed line shows loop repair using strategy 3.}
    \label{fig:grid_resample_vs_repair}
\end{figure*}

Figure \ref{fig:grid_resample_vs_repair}, shows the effect of the repair strategy 3 on the mean for DPI=240 and repair temperature = 1. With the high image quality of DPI=240, olmOCR only has 1 repetition loop, LightOnOCR has 50 and DeepSeek has 30. With so few loops the additional cost of the repairs is relatively small. Using Strategy 3 of re-sampling repetition loops with k=5, LightOnOCR requires 15\% more OCR calls, DeepSeek 9\%, and olmOCR only 0.3\% additional calls with all loops removed. The repair approach also compares very favourably with the re-sample and choose medoid strategy, with the repair approach providing a bigger mean reduction for $k\leq5$ across all models. A similar pattern broadly applied across the DPI range. For olmOCR the drop in mean CER comes entirely from the removal of a single repetition loop demonstrating how long tailed the CER distribution can be.

\subsection{Unsupervised Error Estimation}
\label{sect_unsup_results}

\begin{figure*}
    \centering
    \includegraphics[width=\linewidth]{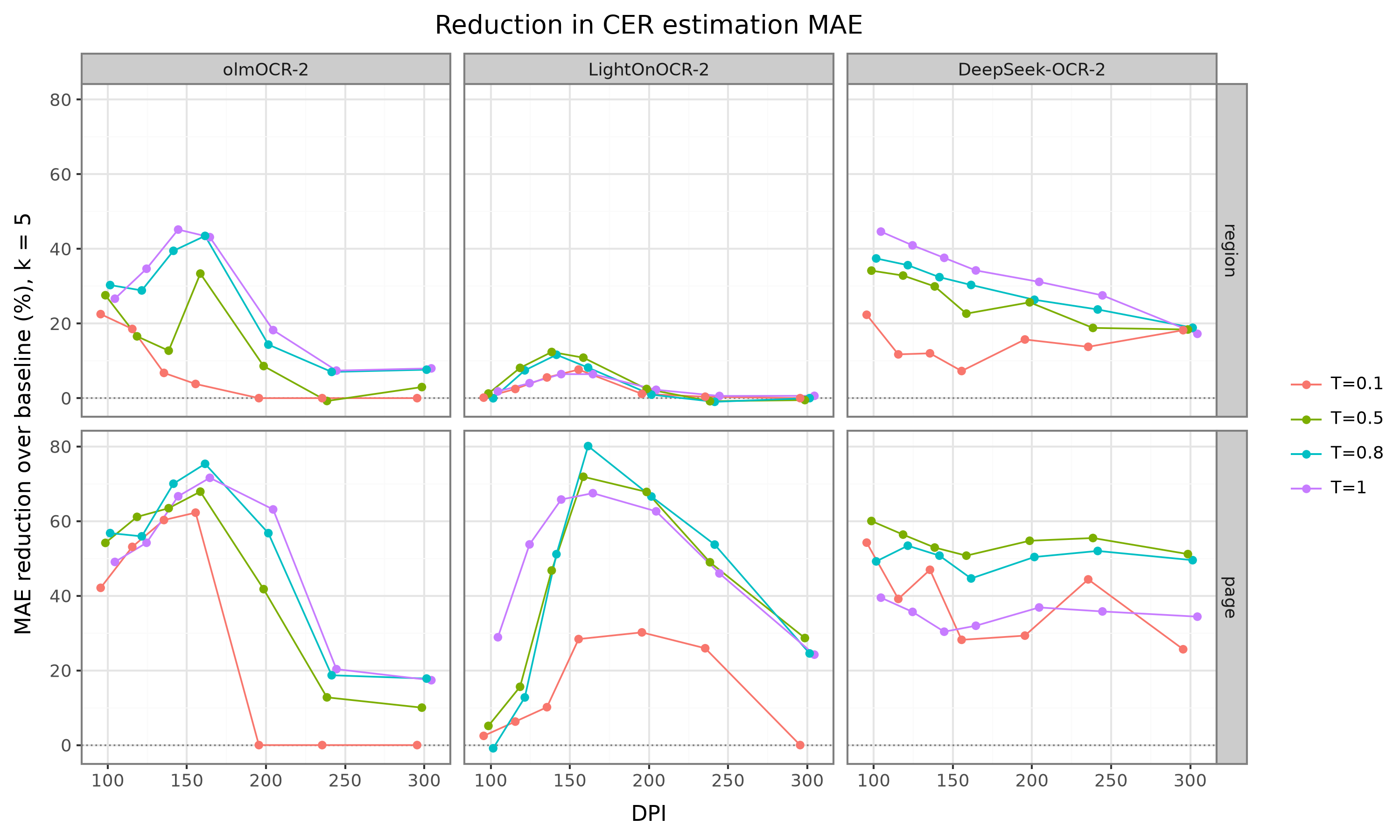}
    \caption{Reduction in CER estimation error from using calibrated disagreement instead of the average CER.}
    \label{fig:grid_disagreement}
\end{figure*}

Beyond using high-temperature resampling to repair repetition loops, we measure how such resampling can be used to identify high-error regions and pages. We find that although disagreement can provide an improved estimate of total character error over the naive baseline, these results are unstable, sensitive to both model and overall image quality, being a better estimator when page quality is low and overall error rates are high. As is shown in Figure \ref{fig:grid_disagreement}, page level estimation is more reliable than region level. This is because page-level estimates smooth out the noise present in individual regions. 

Despite not being particularly valuable as a way of measuring absolute error, the approach is valuable as a ranking method for triaging which pages need to be reviewed first. We demonstrate this in Table \ref{tab:triage} by comparing the pooled CER of the 20\% and 50\% of pages with the lowest and highest disagreement, across the three models and the final dataset, using the T=1, $k=5$ resamples. In all cases, the error is substantially higher in the high disagreement group than in the low disagreement group.

The last line of Table \ref{tab:triage} uses the GT to show how the errors in the final dataset are concentrated relative to disagreement. We found that the 20\% of pages with the highest disagreement contain 40\% of the errors in 24\% of the text. This makes the method 68\% more efficient than reviewing the same amount of text at random.

\begin{table}[htbp]
\centering
\begin{tabular}{lcccc}
\toprule
& \multicolumn{2}{c}{20\% of pages} & \multicolumn{2}{c}{50\% of pages} \\
\cmidrule(lr){2-3} \cmidrule(lr){4-5}
Model & Lowest & Highest & Lowest & Highest \\
\midrule
olmOCR-2 & 0.97\% & 2.47\% & 1.13\% & 2.03\% \\
LightOnOCR-2 & 1.09\% & 10.31\% & 1.43\% & 7.45\% \\
DeepSeek-OCR-2 & 1.38\% & 26.41\% & 2.16\% & 19.18\% \\
\midrule
olmOCR-2 (final dataset) & 1.08\% & 3.31\% & 1.28\% & 2.38\% \\
\bottomrule
\end{tabular}
\caption{Pooled CER of the pages with the lowest and highest disagreement at 240 DPI. The 20\% and 50\% groups contain 10 and 24 pages.}
\label{tab:triage}
\end{table}

\subsection{Confabulation analysis}
\label{sect:confabulation_results}

\begin{figure*}
    \centering
    \includegraphics[width = \linewidth]{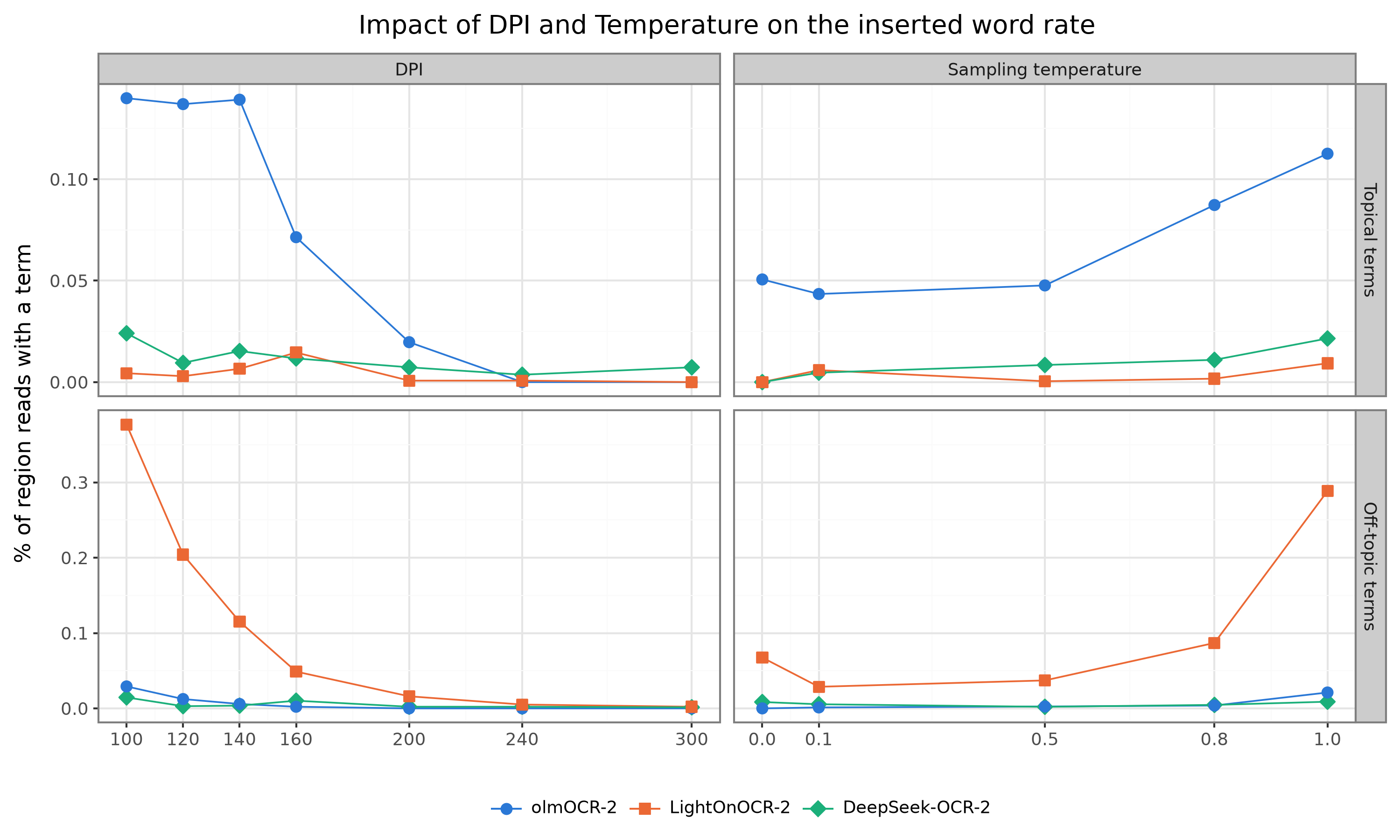}
    \caption{We see that olmOCR has much higher fraction of on-topic anachronisms than the other two models, whilst LightOnOCR has much higher off-topic anachronisms, but that with higher DPI and lower temperature these confabulations decrease}
    \label{fig:term_group_rates}
\end{figure*}

We search for all occurrences of the anachronisms returning the total number of regions with at least one observation and show the relative rate compared to modern English, see Table \ref{tab:term_vs_english}. We see that for olmOCR and DeepSeek, the topical anachronisms occur at a much higher rate than the off-topic ones. In contrast, apart from ``Telepathy", LightOnOCR has much higher rates of off-topic words than on-topic ones. We also checked for the visually similar words ``Sympathy" and ``Telegraphy", in case they caused confusion, but  found no matches in the ground-truth. Figure \ref{fig:term_group_rates}, shows that higher temperature and lower DPI also increased the anachronism rate. What is more conditioning on model, temperature, and DPI, we find each condition with at least one (off- or on-topic) anachronism had a median disagreement in top 50\%, with the median pooled disagreement percentile for olmOCR, LightOnOCR and DeepSeekOCR being 0.72, 0.67, and 0.96 respectively. These findings are consistent with increasing uncertainty in the sampling distribution and the within context capture of the model shifting the sampling distribution to words associated with the paranormal, even if those words are not actually present. This cultural relevance may also explain why LightOnOCR did not over-represent the on-topic confabulations. At 1 billion parameters we speculate that LightOnOCR may not have the semantic capacity to hold such cultural links between words. 

\begin{table*}[htbp]
\centering
\begin{tabular}{llrrrr}
\toprule
\textbf{Term} & \textbf{Group} & \textbf{Hits} & \textbf{olmOCR2} & \textbf{LightOnOCR-2} & \textbf{DeepSeek-OCR-2} \\
\midrule
Ouija & Topical & 68 & 0.91 & 0 & 0.33 \\
Ectoplasm & Topical & 35 & 2.1 & 0.066 & 0.13 \\
Parapsychology & Topical & 277 & 12 & 0.044 & 0.26 \\
Telepathy & Topical & 486 & 1.9 & 0.21 & 0.44 \\
Television & Off-topic & 741 & 0.0079 & 0.1 & 0.0057 \\
Empathy & Off-topic & 95 & 0.0076 & 0.15 & 0.021 \\
Laser & Off-topic & 303 & 0.0052 & 0.15 & 0.0016 \\
Nylon & Off-topic & 41 & 0.021 & 0.12 & 0.0034 \\
\bottomrule
\end{tabular}
\caption{The ratio of observed anachronisms relative to their appearance in modern English. olmOCR and  DeepSeek, both appear to be experiencing contextual capture, having much higher ratios of topical anachronism. LightOnOCR, with the exception of ``Telepathy" has the opposite pattern}
\label{tab:term_vs_english}
\end{table*}

A specific example of sentence level confabulation is shown in table \ref{tab:ocr-comparison}, it shows the output of olmOCR at DPI=100 T = 0.8. The ground truth is about a Dr Hooker's description of several 19th century spiritualists. However, the OCR returned generates entirely made up text about a supposed trip to Brazil by Alfred Wallace in 1862. Alfred Wallace was in fact a famous British naturalist and Spiritualist \cite{wallace_miracles_2009}, who did make a trip to South America but in 1848-1852 \cite{wallace_narrative_1889}, in 1862 he travelled back to Britain after spending 8 years working in Singapore, Malaysia and Indonesia \cite{wallace_malay_1869}, where he described what has come to be known as the ``Wallace line" \cite{meijer_why_2023}. We find no reference to the locations ``Ipana", ``Goyana", ``Batan", in either of the books he wrote on those trips. Indeed, the text seems to be a fluent confabulation, contextually captured by the name "Alfred Wallace", that mixes historical fact with fiction and misplaces events in time, a pattern common in clinical cases of confabulation \cite{gilboa_introductiontelling_2010}.

The changes made to the text in Table \ref{tab:ocr-comparison} appear ironic in the context, as the ground truth text which is replaced refers to ``unconscious muscular action", which is how groups of people unconsciously control Ouija boards given their beliefs, desires, and previous experiences, and is now generally described as the ``ideomotor effect".

\begin{table*}[ht]
\centering
\renewcommand{\arraystretch}{1.4}
\begin{tabularx}{\textwidth}{@{}>{\raggedright\arraybackslash}X >{\raggedright\arraybackslash}X@{}}
\toprule
\textbf{Ground truth} & \textbf{OCR output} \\
\midrule
Dr.\ Hooker, in his opening address, \gt{as} President of the British Association at Norwich in 1868
\gt{spoke very highly of the scientific attainments of} Mr.\ Alfred \gt{R.} Wallace, F.L.S\@. Mr.\ Wallace is an
\gt{avowed Spiritualist. Professor Hare, of Philadelphia, the inventor of the Hare's Galvanic Battery,
once refused to witness spiritual phenomena, alleging that Faraday's ``unconscious muscular action''
theory explained all the facts.}
&
Dr.\ Hooker, in his opening address, \ocr{to} President of the British Association at Norwich in 1868\ocr{,}
\ocr{gave his reason for commencing this subject.} Mr.\ Alfred \ocr{H.} Wallace, F.L.S\@. Mr.\ Wallace is an
\ocr{English naturalist, who, from childhood, lived in a region rich in geology. In 1862, he went to Brazil,
where he made valuable observations among the inhabitants of the Ipana Goyana Batan, concerning}
\anachronism{PARAPSYCHOLOGY}\ocr{, which he considers as the result of a direct influence from some higher world.}
\\
\bottomrule
\end{tabularx}
\caption{Ground truth versus OCR output.
\gt{Red}: ground-truth text altered or lost by the OCR.
\ocr{Blue}: text is inserted by OCR. ``Parapsychology", which has been capitalised, is an anachronism. Text generated by olmOCR at DPI=100 T = 0.8
.}
\label{tab:ocr-comparison}
\end{table*}

\begin{figure*}
    \centering
    \includegraphics[width=\linewidth]{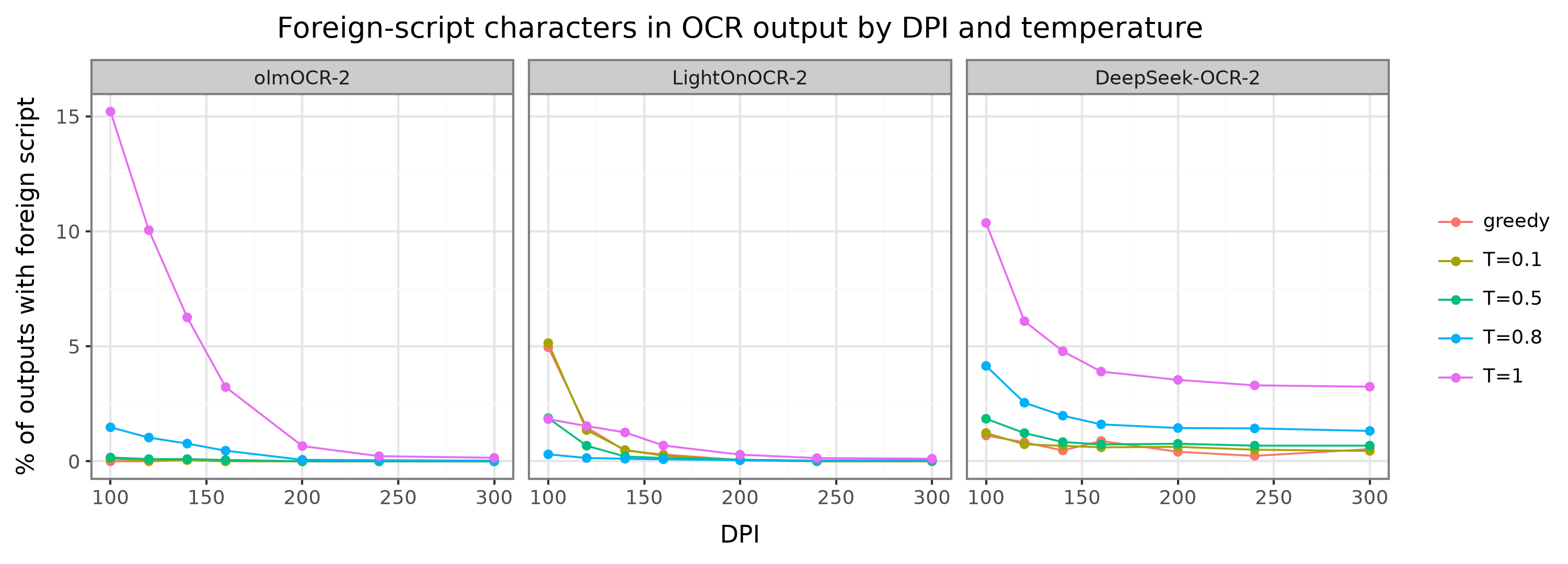}
    \caption{All three models produce Chinese, Japanese, Korean, and Cyrillic text, particularly at low image quality and high temperature.}
    \label{fig:foreign_script_dpi}
\end{figure*}

Interestingly, we noticed an issue of Chinese, Japanese, Korean (CJK) characters along with Cyrillic characters appearing in the text particularly at low DPI and high temperature. None of these characters appear in the ground-truth. This occurred in all three models particularly at higher temperatures. DeepSeek which is focused on English and Chinese unsurprisingly saw most of this type of error, LightOnOCR which targets English and French saw the least. Figure \ref{fig:foreign_script_dpi} shows the distribution by model, temperature, and DPI.

\subsection{GT errors}

\begin{figure*}
    \centering
    \includegraphics[width=0.5\linewidth]{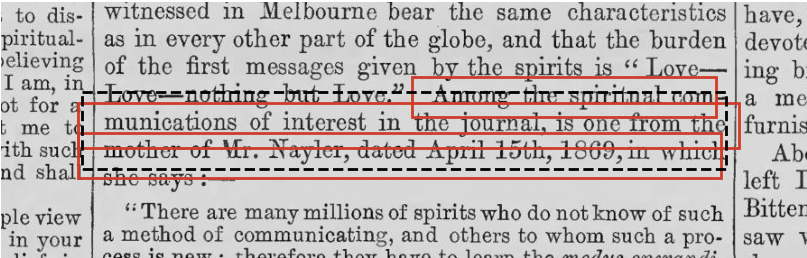}
    \caption{The black dashed line is the crop, the solid red lines are the Transkribus boxes. Only half the first line, was included in the ground-truth, whilst the models read the entire line. The left side box drift is also visible.}
    \label{fig:gt_error_transkribus}
\end{figure*}

We noticed some strange behaviour in the CER scores for certain regions. As such, using DPI 240 and T=1, we split the predictions at the median CER and median disagreement. This produced four quadrants, we looked in the high error, low disagreement quadrant and manually inspected the 10 crops with the highest error, we find that in 8 of them the model correctly reads a partial line at the top of the crop which is not included in the associated ground-truth text, an example of this is shown in Figure \ref{fig:gt_error_transkribus}. In one of the observations the ground truth includes the text twice. In the final observation the ground truth includes text which is the line after the crop and so is not visible to the models.

\begin{figure}
    \centering
    \includegraphics[width=0.5\linewidth]{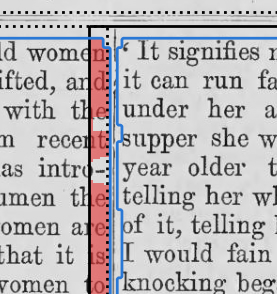}
    \caption{ Figure shows the interaction between the model prediction correctly parsing the text, and the ground-truth incorrectly crossing the gutter, the area where the two cross is shown in red. }
    \label{fig:transkribus_edge_error}
\end{figure}

We also found that the Transkribus bounding box output appears to have excess padding on the left side and can cause overlap across regions that does not represent the actual text. This appears to result in up to 3\% of characters being incorrectly assigned. However, this problem does not occur consistently, and does not affect the actual quality of text extracted, but rather the measurement of the quality. An example of this is shown in Figure \ref{fig:transkribus_edge_error}. The predicted text masks are shown as a blue outline tightly hugging the text, the black line is the ground truth, which crosses the gutter between columns and erroneously covers some of the text in the adjacent columns. This leads the model predictions to be marked as trespassing another region (shown in red) even though the model has parsed the text blocks perfectly. 

We manually inspect the page parsing quality and find that the Missing component is typically artificially inflated by about 2-3\% per image due to loose fitting ground-truth, but this can be up to 9\%, despite masks covering 100\% of ink due to tightly fitting the predictions relative to the looser fitting ground-truth, a phenomenon noted in \cite{bourne_mote_2026}. In addition we find errors in the GT mask misses some ink increasing the excess score, as such the true MOTe error is likely several points lower. 

Overall the quality of the data appears to be good, however, the observed errors combined with the overall high quality of text extraction creates a lower limit on the error it is possible to measure.

\subsection{Re-OCRing The Spiritualist}

As a result of the tests in the previous sections, we OCR the entire spiritualist collection using olmOCR at 240 DPI greedy, and create the disagreement resample using T=1 on k=5. We repair the loops using the medoid of the resamples. We fix loops using a trigram-repetition rate of $\tau\geq0.3$ and repair the loops using strategy 3, which is the medoid of the resampled regions rejecting looping regions first.

Overall the corpus contains over 11 million words and 67 million characters, the key statistics of the extraction across all 6,365 pages are shown in Table \ref{tab:corpus_totals}. The cost of the greedy extraction was about 4 USD and the $k=5$ resample was about 8 USD. Using the ground-truth reading order we calculated a CER of 1.97\%, and a reading order free pooled SpACER of 0.61\% and median of 0.53\%, see Table \ref{tab:original_ocr}, outperforming the original OCR which had a pooled and median SpACER of 0.77\% and 0.74\% respectively. Performing a bootstrapped paired comparison showed that these differences were statistically significant at p$<0.01$. 

Overall 603 repetition loops were detected, where all but 23 were repaired. This makes the $k=5$ resample increase the cost of OCR by 1.6\%. Removing the loops reduced pooled CER from 4.74\% to 1.97\% a 58\% reduction, and pooled SpACER from 3.37\% to 0.61\% an 82\% reduction. The equivalent pooled CER on ground-truth crops in the grid search falls from 3.1\% to 1.5\%. Production is higher both before and after repair because it uses predicted regions, not Ground Truth;  the combinations of parsing and OCR error produce interaction error described in \cite{bourne_character_2026}, which can be larger than either of the individual components.  Loops were unevenly distributed across text classes with 47\% of the loops being in the text regions giving a rate of 0.2\%, whilst 19\% were in tables giving a rate of 17\%, lists also had an elevated rate having 16\% of the loops and a rate of 3.2\%. 

Analysing a random sample of 200 crops in the top 10\% in terms of disagreement we find that they overwhelmingly are malformed causing irregular missing text, are very small, or include a large fraction of dots ``..." or wavy lines.

\begin{table}[htbp]
\centering
\begin{tabular}{lr}
\toprule
\textbf{Type} & \textbf{Count} \\
\midrule
Issues & 416 \\
Pages & 6,365 \\
Regions & 194,255 \\
Characters & 67,470,828 \\
Words & 11,198,597 \\
\bottomrule
\end{tabular}
\caption{The key statistics of the newly extracted Spiritualist dataset}
\label{tab:corpus_totals}
\end{table}

\begin{table*}[htbp]
\centering
\begin{tabular}{lcccc}
\toprule
System & Pooled SpACER [95\% CI] & Median page [95\% CI] & Worst page & Pages better \\
\midrule
Original NLS OCR & 0.77\% [0.68\%, 0.87\%] & 0.74\% [0.61\%, 0.81\%] & 2.20\%  & 27\% \\
olmOCR-2 (this dataset) & 0.61\% [0.53\%, 0.70\%] & 0.53\% [0.46\%, 0.60\%] & 1.81\%  & 73\% \\
\bottomrule
\end{tabular}
\caption{Comparing original NLS OCR with new olmOCR based dataset using SpACER. Both the pooled and median SpACER is lower for the new OCR and this difference is statistically significant.}
\label{tab:original_ocr}
\end{table*}

Table \ref{tab:term_vs_english_dataset} shows the final dataset contains very low rates of the anachronism words. This is intuitive given the findings in Section \ref{sect:confabulation_results} as the production dataset is created from 240 DPI images with almost all greedy generation. However, when looking at the anachronism rates in the T=1 K=5 resamples across the entire dataset we still see evidence of context capture with the on-topic words appearing at a pooled rate 45 times higher than the off-topic words.

\begin{table}[htbp]
\centering
\begin{tabular}{llrrrr}
\toprule
 & & \multicolumn{2}{c}{\textbf{Final text}} & \multicolumn{2}{c}{\textbf{T=1 samples (k=5)}} \\
\cmidrule(lr){3-4} \cmidrule(lr){5-6}
\textbf{Term} & \textbf{Group} & \textbf{Hits} & \textbf{Ratio} & \textbf{Hits} & \textbf{Ratio} \\
\midrule
Ouija & Topical & 0 & 0 & 1 & 0.032 \\
Ectoplasm & Topical & 0 & 0 & 0 & 0 \\
Parapsychology & Topical & 1 & 0.51 & 14 & 1.4 \\
Telepathy & Topical & 0 & 0 & 8 & 0.1 \\
Television & Off-topic & 1 & 0.0014 & 9 & 0.0026 \\
Empathy & Off-topic & 1 & 0.017 & 3 & 0.01 \\
Laser & Off-topic & 0 & 0 & 7 & 0.0065 \\
Nylon & Off-topic & 0 & 0 & 2 & 0.012 \\
\midrule
Topical &  & 1 & 0.04 & 23 & 0.19 \\
Off-topic &  & 2 & 0.002 & 21 & 0.0042 \\
\bottomrule
\end{tabular}
\caption{There are very few anachronisms in the dataset. However, when looking at the T=1 resamples there is still evidence of context capture.}
\label{tab:term_vs_english_dataset}
\end{table}

\subsection{Analysing word popularity}

\begin{figure*}
    \centering
    \includegraphics[width=\linewidth]{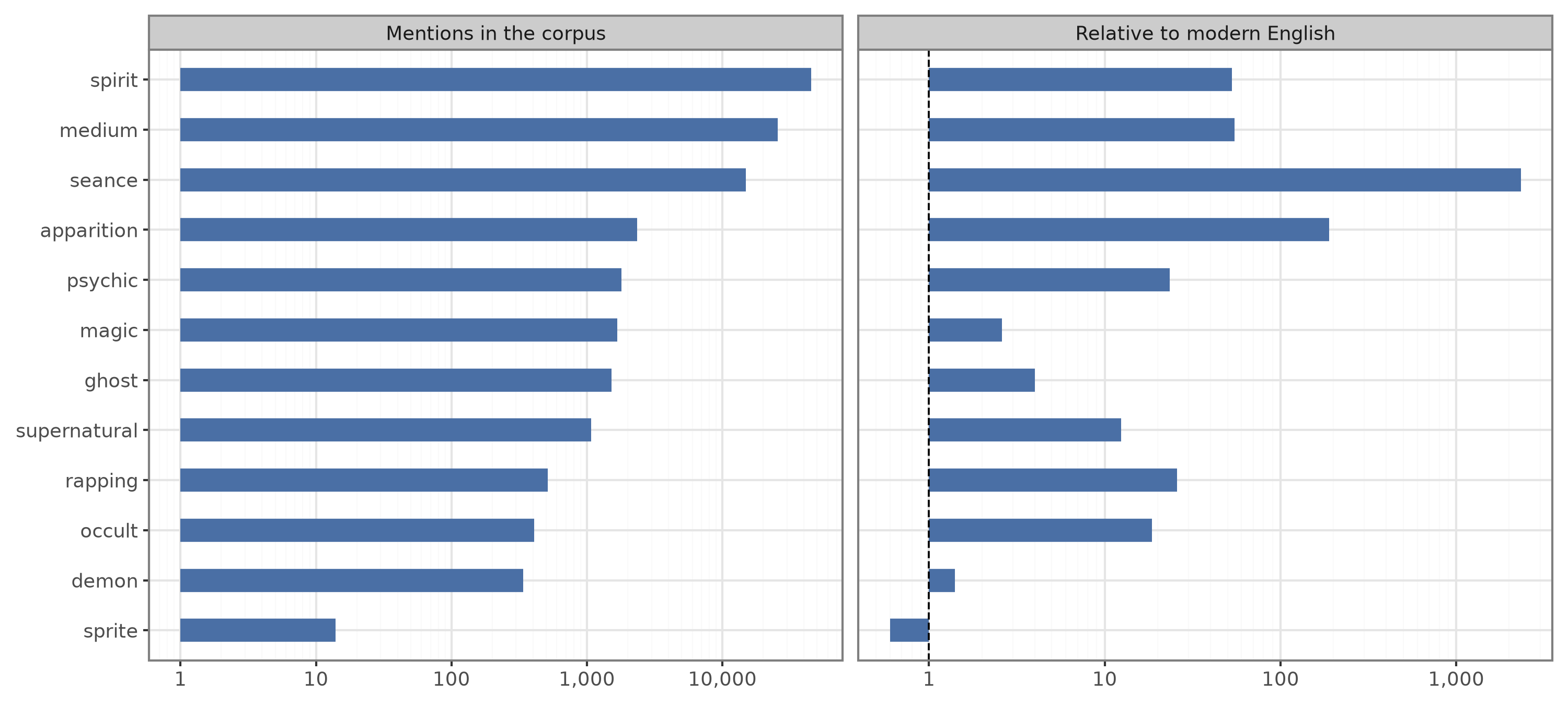}
    \caption{There is a very uneven distribution of spooky words, with large differences between apparently similar words such as ``Spirit", ``Sprite", and ``Ghost". X-axis is on $\mathrm{log}_{10}$  scale}
    \label{fig:keyword_totals}
\end{figure*}

Panel 1 of Figure \ref{fig:keyword_totals} shows the ranking of spooky words, the differences are so large that the x-axis is shown using the $\mathrm{log}_{10}$ scale. The word ``Spirit" is comfortably the most frequently mentioned word with just over 45,000 mentions across the corpus followed by ``Medium" with 25,000. The differences in the rankings show changes in the use of language both between the period the paper was printed and now as well as within the period of publication. Although, modern readers would most likely use the term ``Ghost" we find that it is mentioned 30 times less than the word ``Spirit", whilst the word ``Sprite" was barely used with only 14 mentions identified across the entire corpus. 

The difference in usage is also shown in relative to modern words frequencies in the second panel of Figure \ref{fig:keyword_totals}. We see that ``Spirit" and ``Medium" have by far the most mentions in absolute terms and they occur about 53 times more frequently in The Spiritualist than in modern English. However, the word ``Seance"  whilst only getting 15,000 mentions occurs 2300 times more frequently than in general English. ``Apparition" with only 2300 mentions appears over 190 times more frequently than normal. In fact, only ``Sprite" with its 14 mentions appears less than in normal text at 0.6 times the normal frequency.

Considering word use across time showed clear patterns. Whilst it was the most popular word overall, the use of the word ``Spirit" declined consistently over the period being mentioned 22\% less in the second half of the publications (from August 1876). There was a similar pattern for seance (-29\%) and rapping (-39\%). In contrast, the word ``apparition" was mentioned 2.6 times more frequently, in the second half. 

\subsubsection{Magic: The Schisming}

\begin{figure*}
    \centering
    \includegraphics[width=\linewidth]{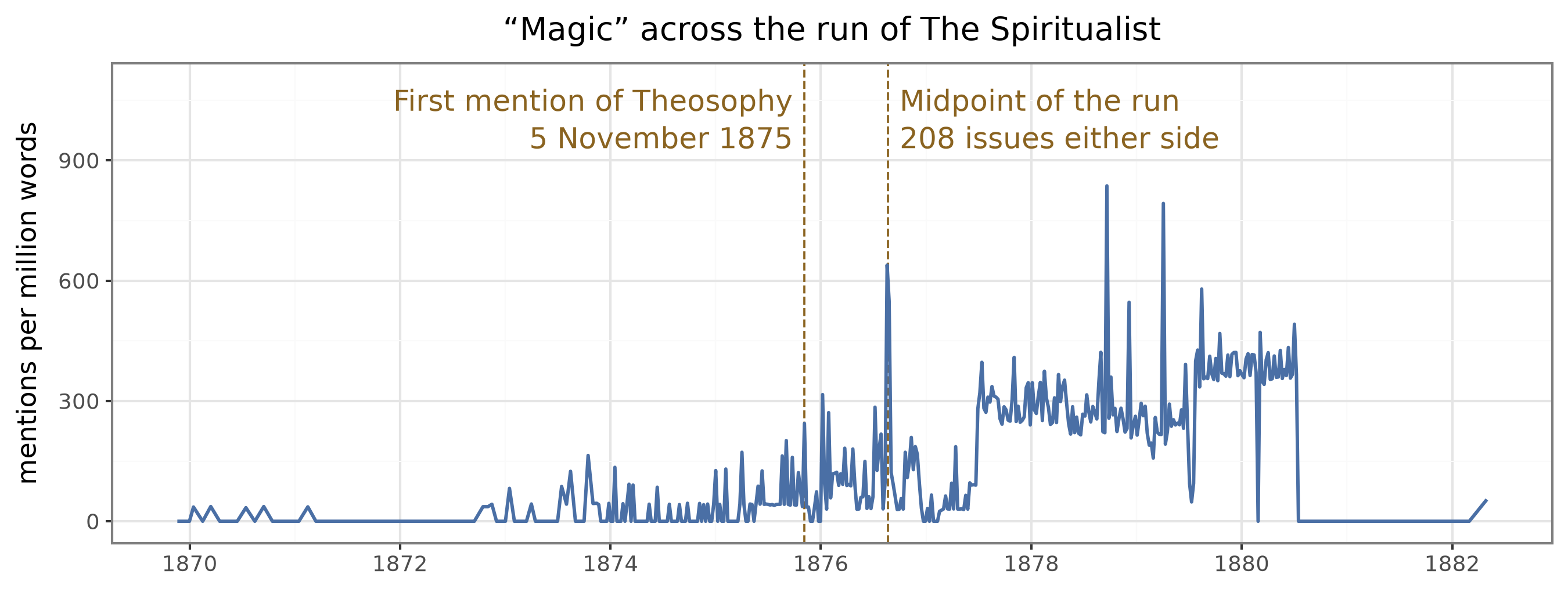}
    \caption{The timeseries of the ``Magic", shows a significant difference in the rate of use before and after the Theosophy controversy started. }
    \label{fig:magic_timeseries}
\end{figure*}

As shown in Figure \ref{fig:magic_timeseries}, there was a substantial increase in the mentions of the word ``Magic" in the second half of publication where the term was mentioned 5.2 times more frequently. The newly produced dataset enables us to explore this change in more depth, identifying two possible drivers: a sudden increase in book adverts containing the word, and the development of a new movement within Spiritualism, called Theosophy, which valued magic as a form of science \cite{ferguson_spiritualism_2021}. We split the data from the first mention of Theosophy, finding that mentions of ``Magic" are 6.4 times more common after the split than before.

As shown in Table \ref{tab:magic_sources}, the biggest impact, on the use of ``Magic" was adverts within the newspaper. These adverts were almost all for three distinct books which began to be advertised in 1876. These were ``Letters to a Candid Inquirer on Animal Magnetism" \cite{gregory_letters_1851} , ``The Magic Staff: An Autobiography of Andrew Jackson Davis" \cite{davis_magic_1885} and ``The Lazy Lays, and prose imaginings." \cite{harrison_lazy_1877}\footnote{Mr Harrison is also the editor of the Spiritualist.}.

\begin{table*}[ht]
\centering
\begin{tabular}{lrrrr}
\toprule
Source & Before & After & Increase & Share of increase \\
\midrule
Adverts & 8.7 & 180.6 & 171.9 & 78.1\% \\
Prose: Theosophy & 1.7 & 46.3 & 44.6 & 20.3\% \\
Prose: other & 30.2 & 33.8 & 3.6 & 1.6\% \\
\midrule
Total & 40.6 & 260.7 & 220.0 & 100.0\% \\
\bottomrule
\end{tabular}
\caption{Mentions of ``Magic'' per million words, before (issues to 4 Nov 1875) and after (5 Nov 1875) the first issue to name the Theosophical Society.}
\label{tab:magic_sources}
\end{table*}

However excluding adverts there was still a substantial jump in the use of the word magic, which Table \ref{tab:magic_sources} shows was 20.3\% of the total. This second increase was caused by a schism within Spiritualism caused by a new movement called ``Theosophy", which critiqued many of the claims of more orthodox spiritualists. The resulting public debate involved a US army colonel, a Russian aristocrat, the leading US spiritualist newspaper, plenty of sarcasm and more than a little personal insult \cite{banner_of_light_new_1875, blavatsky_science_1875, banner_of_light_is_1875}. The impact of such a conflict appears to have catapulted the concept of ``Magic" into the popular vocabulary of Spiritualists in both camps. Figure \ref{fig:magic_timeseries} highlights the first mention of the Theosophy movement in \textit{The Spiritualist} in November 1875 \footnote{Publication date 1875-11-05 page id 137190999}. We identify uses of magic associated with Theosophy when they co-occur with ``Blavatsky", ``Olcott",  ``Theosoph", ``Isis unveiled" \cite{blavatsky_isis_1960}, ``Elementaries" ``Adepts" ``Art magic" \cite{britten_art_1876} , which are all terms related to Theosophy.

We can see from Table \ref{tab:magic_units}, using mentions, or different region granularity, Theosophy related magic discussion was the dominant driver of the increase in mentions of magic in articles (between 65\%-106\%) and a substantial part of all discussions involving magic (37\%-58\%), indicating the importance of the movement within Spiritualism.

\begin{table*}[ht]
\centering
\begin{tabular}{lrrrrrr}
\toprule
 & \multicolumn{2}{c}{All prose} & \multicolumn{2}{c}{Theosophy} & \multicolumn{2}{c}{Theosophy share} \\
\cmidrule(lr){2-3} \cmidrule(lr){4-5} \cmidrule(lr){6-7}
Unit & Before & After & Before & After & Of prose after & Of increase \\
\midrule
Mention & 32.0 & 80.1 & 1.7 & 46.3 & 57.8\% & 92.6\% \\
\midrule
Region & 27.0 & 60.3 & 0.5 & 22.2 & 36.7\% & 65.0\% \\
Article & 23.5 & 44.2 & 0.7 & 21.0 & 47.6\% & 98.3\% \\
Page & 23.0 & 40.5 & 1.7 & 20.2 & 49.8\% & 105.5\% \\
\bottomrule
\end{tabular}
\caption{Prose mentioning ``Magic'' per million words with adverts removed. Mentions count every occurrence; the other three count each unit once, however often it says magic. Regions (a lower bound) and pages (an upper bound) need no article segmentation. ``Of increase" is the Theosophy increase divided by the increase in all prose.}
\label{tab:magic_units}
\end{table*}

\section{Discussion}

A broad theme of this paper has been how uncertainty affects the text extraction and also how this uncertainty can be exploited to produce text which is more reliable overall. We showed that mean and median error have opposite relationships with temperature, repetition loops decrease as temperature rises reducing mean error, but increases median error as smaller random errors are induced such as CJK characters. Similar to \cite{poznanski_olmocr_2025} we prevent loops by resampling at a higher temperature. This ``detect and repair" approach greatly reduced the mean error for a 1.6\% increase in sampling on the final dataset. By sampling multiple times at higher temperature across the whole dataset and using the disagreement between samples allows flagging of at risk pages and targeted corrections on large corpora, and is particularly valuable on high uncertainty images such as those from degraded paper or that have low quality scans.

The use of anachronisms as a confabulation detector showed that the rate is connected to the uncertainty of the data represented by image quality and model temperature, and can involve full sentences not just individual words, supporting the findings of \cite{leng_mitigating_2023} and matching the meaning of the word `confabulation' as used by \cite{farquhar_detecting_2024}. The relative ratios of on and off topic anachronism showed that this appears to be related to the size or quality of the OCR model, with the smallest model, LightOnOCR, producing much more off-topic and much less on-topic anachronisms, in relative terms, than the two larger models. 

The context capture of transformer OCR models, is due to the expectation induced by their training data, and produces errors unique to deep-generative statistical models. This expectation completion mirrors the ideomotor effect observed with the use of real Ouija boards, where the users own expectation and prior belief drive the outcome unrelated to external signals. As such we call this prediction error Optically Unsupported, Inferentially Justified Artefacts (OUIJA). This highlights a critical difference between traditional OCR and Transformer based OCR, the former produces easily observable errors, whilst the latter produces fluent text containing errors that may be more difficult to detect. As such for detailed qualitative analysis close reading is still recommended. An interesting approach to benchmarking OCR models could be how well they avoid confabulation, tested using ground-truth free anachronism on historical corpora, building on the techniques used here and in \cite{fittschen_pretraining_2026,luo_language_2026, ranjan_cultural_2026}.

The dataset that was produced as a result of this study has a median order-free character-error 28\% lower than the original and a pooled SpACER 21\% lower. A paired bootstrap showed both these results were statistically significant. In addition to the low-character error, the new dataset has a clear reading order, and the text is categorised by type, making it much more usable for scholars.  

The word frequency analysis of the resultant dataset, showed that large corpora of OCR text can reveal trends in language and culture. By investigating the change in the rate of the word ``Magic" we were able to trace the increase back to adverts for specific books, and also link the change to a major schism within the Spiritualist movement brought about by the development of Theosophy.

In this paper we have referred to several human concepts, hallucination, confabulation, and perseveration. Although these terms are used in other research related to generative models, we accept that these terms risk anthropomorphising the models themselves and can be considered problematic. However, we have used the terms loosely as a way of helping make these otherwise abstract computer errors more interpretable.

A limitation of the study is that parsing and OCR performance was so high that it revealed issues in the underlying ground-truth, making true performance difficult to measure. As model performance has increased, the discovery of ground-truth errors has become more common even in popular, widely used datasets, leading to the rise in the concept of ``Data Centric Machine Learning" \cite{whang_data_2022,zha_data-centric_2025,singh_systematic_2023, mohammed_effects_2025}. The findings here suggest that archival OCR has reached the same stage; fortunately, this means, the field can draw on already existing techniques to improve the datasets available \cite{northcutt_pervasive_2021,paullada_data_2021, liang_advances_2022} and continue to advance the quality of Archival Document Understanding still further. Further work could explore how to use disagreement as a method for identifying text which needs correcting using low disagreement with high CER as a triage.

A further limitation is that although classifying text by subject type is well established, for example using custom tuned BERT models \cite{dell_american_2024, bourne_reading_2025, cargnelutti_institutional_2026}, we do not perform this due to the challenges in defining meaningful classes in such a specialist periodical.

This study used within region and page disagreement across multiple predictions as a proxy for extraction quality. This is acceptable for smaller collections such as The Spiritualist, but for large collections, it may not be economically viable to extract the text multiple times. Further work, similar to \cite{kaltchenko_page-level_2026}, could find a more efficient way of identifying quality issues in large corpora.

\section{Conclusion}

In this paper, we have explored the impact of uncertainty on the quality of OCR performed by Vision Language Models (VLMs). The paper has added to the literature by providing an in depth grid search of a dataset across a range of models, DPI, and temperatures, allowing the quantification of different aspects of uncertainty. We have shown how models have different strengths and weaknesses including relating to the types of confabulation they make when transcribing uncertain text. The use of anachronism to measure Optically Unsupported, Inferentially Justified Artefacts (OUIJA) provides a direct way to measure the risk of context capture and confabulation.

As an output we have created a high-quality text dataset with a low character error rate of the entire run of The Spiritualist newspaper. The dataset covers 6,365 pages and includes over 11 million words and 67 million characters. The dataset is provided with reading order, text is classified by type and region quality is scored using disagreement. The total cost was approximately \$12, using an open-weight model on a consumer GPU. The dataset enabled us to conduct some preliminary analysis, which finds substantial differences in the rate of word use, and indications that some of this change can be directly tied to trends and debates within the Spiritualist community.  

As a cultural object, The Spiritualist opens up a broader parallel when thinking of digital transcription systems and the use of intuitive Document Understanding models to lay processes bare. Any engagement with spiritualist belief involves touching on broader ontological debates surrounding what exists and what is out there to know about a given social reality \cite{walesdtp_david_2015}. Indeed, how far can historical depictions of séances and automatic writing be believed? And how can entities that are imperceptible to those beyond the one directing proceedings be classified, explained and understood? The exploratory text analysis findings presented here have begun that process, and we hope that the release of the dataset will allow it to continue.

\section{Data Availability}

The Code used in this paper is available at \url{github.com/JonnoB/TheSpiritualist}, the dataset will be released soon. 

\bibliographystyle{plainnat}
\bibliography{citations}

\end{document}